\documentclass[conference]{IEEEtran}
\IEEEoverridecommandlockouts

\usepackage[noadjust]{cite}
\usepackage{amsmath,amssymb,amsfonts}

\usepackage{graphicx}
\usepackage{url}
\usepackage{booktabs}
\usepackage{tabularx}
\usepackage{multirow}
\usepackage{textcomp}
\usepackage{xcolor}

\def\BibTeX{{\rm B\kern-.05em{\sc i\kern-.025em b}\kern-.08em
    T\kern-.1667em\lower.7ex\hbox{E}\kern-.125emX}}
    
\begin{document}
\bstctlcite{IEEEexample:BSTcontrol}

\title{Beyond Task Scores: Probing What Wireless Channel Foundation Models Learn}

\author{\IEEEauthorblockN{Berkay Guler\IEEEauthorrefmark{1}, Giovanni Geraci\IEEEauthorrefmark{2}, and Hamid Jafarkhani\IEEEauthorrefmark{1}\thanks{This work was supported in part by NSF Awards CNS-2229467 and CCF-2328075. G.~Geraci was supported in part by grants PID2024-156488OB-I00, CEX2021-001195-M, and CNS2023-145384.}}

\IEEEauthorblockA{\IEEEauthorrefmark{1}Department of Electrical Engineering and Computer Science, University of California, Irvine, CA, USA}
\IEEEauthorblockA{\IEEEauthorrefmark{2}Department of Engineering, Universitat Pompeu Fabra, Barcelona, Spain}}

\makeatletter
\let\orig@titlepagestyle\ps@IEEEtitlepagestyle
\def\ps@IEEEtitlepagestyle{\orig@titlepagestyle\def\@oddhead{\parbox[b]{\textwidth}{\centering\footnotesize This work has been submitted to the IEEE for possible publication. Copyright may be transferred without notice, after which this version may no longer be accessible.}}\let\@evenhead\@oddhead}
\makeatother
\maketitle

\begin{abstract}
Wireless channel foundation models (WCFMs) are pretrained once and reused for many tasks, yet little is known about what their representations capture and what they lose. Each WCFM is pretrained on its own data and scored on its own downstream tasks, so these scores cannot be compared across models and cannot show which design and data choices shape what a WCFM learns. We propose ChaSE, a framework that defines 24 physical quantities of the link, the delays, the angles of departure and arrival, and the motion, with ground truth from ray-traced paths. ChaSE probes 
representations for each quantity with linear and nonlinear probes, and it separates information that is readily available, present but entangled, or lost relative to the raw channel. We apply ChaSE to six published WCFMs pretrained on the same 
channels and to one WCFM pretrained on data that differ in one property at a time. As sanity checks, ChaSE recovers the expected effects of power normalization and of removing motion or multipath from the pretraining data. Beyond these checks, it reveals effects that task scores hide, such as a loss term that entangles the angle of departure and an asymmetric transfer between scene types, which makes it a systematic tool for WCFM design. We release ChaSE and our channel generator CSIGen as open-source 
software.
\end{abstract}

\section{Introduction}

Wireless channel foundation models (WCFMs) learn a general channel representation from unlabeled data~\cite{AliChaAlk2025, LiuLiuGao2026, GulGerJaf2026a}. A WCFM is pretrained once and then serves many downstream tasks, typically through compact task-specific heads~\cite{AliChaAlk2025, LiuLiuGao2026, RavShl2026, AboMohAbo2025}. Many WCFMs have appeared in the last two years, with different pretraining objectives and architectures. Most of these learn by reconstructing the masked parts of the channel in the input space~\cite{AliChaAlk2025, LiuLiuGao2026, AliMalHam2026, AboMohAbo2025, JiaRuaXu2026, GulGerJaf2026a, GulGerJaf2026b, GulGerJaf2026c}, while~\cite{MohAboAbo2026} predicts the masked content in the latent space. Other works use contrastive learning, for example, to align the frequency-domain and the delay-domain forms of the same channel~\cite{JiaYuLi2025}, or to align the channel with a description of its environment~\cite{JiaXiaXu2025}. Another work combines masked reconstruction with contrastive learning~\cite{GulGerJaf2026a}. A recent method uses neither objective and is pretrained by predicting the next path, with the paths of a channel as tokens~\cite{GudSzeJoe2026}. 

WCFMs are pretrained on different datasets and evaluated on different 
tasks, such as beam prediction, line-of-sight (LoS) classification, localization, and channel estimation~\cite{AliChaAlk2025, GulGerJaf2026a, RavShl2026, JiaYuLi2025}. %
These tasks rely on the same underlying channel, characterized by the gains, delays, departure and arrival angles, and Doppler shifts of its propagation paths. We call these quantities and their %
statistics the \emph{channel semantics}. 
Task scores~\cite{GulGerJaf2026a, GulGerJaf2026b, GulGerJaf2026c, MohAboAbo2026, YazGha2026} and embedding visualizations~\cite{GulGerJaf2026a, LiuLiuGao2026, YazGha2026} provide limited evidence of which channel quantities are accessible in a representation, making it difficult to compare WCFMs and assess their suitability for new tasks~\cite{KhaAlAls2026,PacRodAbo2026}. 

The pretraining data shape what a WCFM learns~\cite{LiuLiuGao2026, AboMohAbo2025}. However, almost all works keep their pretraining data fixed, so the effect of the data is mixed with that of the architecture and the learning objective~\cite{PacRodAbo2026}. The few works that vary the data grow its amount or its sources and measure only task scores or reconstruction errors~\cite{LiuLiuGao2026, AboMohAbo2025, JiaRuaXu2026, ZhaLyuRen2026}. Thus, it remains unclear how a single property of the data, such as the user mobility or the multipath richness, affects the representation.

We address these gaps with ChaSE (Channel Semantics Evaluation), which trains small linear and nonlinear probes to predict physical quantities from frozen WCFM representations. Its per-quantity scores help identify candidate models for tasks that depend on those quantities, such as angles for beam management or Doppler for mobility. They also show which quantities a design or data choice makes easier or harder to extract, providing a common basis for studying pretraining objectives and datasets.

Site-specific ray tracing provides the path parameters needed by ChaSE and lets us vary individual channel properties. We generate the channels with CSIGen\footnote{\url{https://github.com/BerkIGuler/CSIGen}}, our open-source tool built on Sionna RT~\cite{AitHoyNim2025}. From the ray-traced paths, we compute 24 physical quantities as probe targets, such as the angles of the strongest path and the delay spread. We also release ChaSE as an open-source, model-agnostic evaluation tool\footnote{\url{https://github.com/BerkIGuler/ChaSE}}.

We demonstrate ChaSE in two settings. First, we compare LWM~\cite{AliChaAlk2025}, LWM-Temporal~\cite{AliMalHam2026}, WiMamba~\cite{RavShl2026}, WiMAE and ContraWiMAE~\cite{GulGerJaf2026a}, and PilotWiMAE~\cite{GulGerJaf2026b, GulGerJaf2026c} with its variants, all pretrained from scratch on the same data. We evaluate them on clean and noisy channels and on scene types not seen during pretraining. Second, we pretrain one WCFM on datasets that differ in one property at a time, varying user mobility, multipath richness, scene type, and dataset size. These studies recover expected physical effects and show how ChaSE can inform model design and data selection by identifying which channel quantities are readily accessible and which remain difficult to extract. Our goal is to provide a framework that makes it easy to evaluate the effects of different properties of the models and data.

\section{The ChaSE Framework}
\label{sec:framework}

\subsection{Channel Semantics as Probe Targets}
\label{sec:targets}

From the paths of each channel and the interactions along them, we compute 24 quantities (see  Table~\ref{tab:targets}) in five groups: link, delays, angles of departure, angles of arrival, and motion in the scene. Together, they describe the strength of the link, its multipath structure in delay and angle, and its variation over time. The LoS power share is defined on every link and is zero without a LoS path. The K-factor resolves how strong the LoS path is on the links that have one. We take each angle in the frame of the array that observes it. An angle cannot be regressed directly, since $-\pi$ and $\pi$ are the same direction. Its sine alone is also ambiguous, since it cannot tell $\theta$ from $\pi-\theta$. Therefore, we probe each angle through the pair of its sine and cosine, which is continuous and one-to-one.

\begin{table*}[t]
\caption{The 24 probed quantities and their probe targets.}
\vspace{-0.1in}
\label{tab:targets}
\centering
\footnotesize
\begin{tabularx}{\textwidth}{@{}llXc@{}}
\toprule
Group & Quantity & Definition & Target \\
\midrule
\multirow{6}{*}{Link} & Distance & 3D distance between the base station and the user & log \\
 & Path gain & total power gain of all paths & dB \\
 & K-factor & power of the LoS path over the power of all other paths & dB \\
 & Power shares (4) & share of the power in the LoS path, and in the paths with at least one diffraction, specular reflection or refraction & lin. \\
 & Strongest path (2) & its share of the power, and its number of interactions (0 for a LoS path, 1 for a single reflection or diffraction) & lin. \\
\midrule
\multirow{3}{*}{Delay} & Delay spread & RMS spread of the path delays & log \\
 & First delay & delay of the earliest path, which on NLoS links includes the extra delay of its detour & lin. \\
 & Excess delay & delay of the strongest path minus the first delay & lin. \\
\midrule
\multirow{2}{*}{Departure}
 & AoD, ZoD & azimuth (AoD) and zenith (ZoD) angles of departure of the strongest path
 & sin, cos \\
 & ASD, ZSD & 
RMS azimuth (ASD) and zenith (ZSD) spreads of departure
 & lin. \\
\midrule
\multirow{2}{*}{Arrival}
 & AoA, ZoA & 
azimuth (AoA) and zenith (ZoA) angles of arrival of the strongest path
 & sin, cos \\
 & ASA, ZSA & 
RMS azimuth (ASA) and zenith (ZSA) spreads of arrival
 & lin. \\
\midrule
\multirow{3}{*}{Motion} & Doppler shift (2) & signed Doppler shift of the strongest path, and its magnitude
 & lin. \\
 & Largest Doppler & largest Doppler magnitude over the paths & lin. \\
 & Speed & speed of the user & lin. \\
\bottomrule
\end{tabularx}
\par\vspace{2pt}
\begin{minipage}{\textwidth}\footnotesize
Targets: the value itself (lin.), its base-10 logarithm (log), or its value in dB. Path powers are averaged over the antenna pairs, and spreads and shares weight each path by its power. Azimuth spreads are taken around the circular mean, and zenith spreads around the arithmetic mean. The delay spread is taken in log scale after adding 1~ns, since it is zero for a single path.
\end{minipage}
\vspace{-0.2in}
\end{table*}

\subsection{Probing Mechanics}
\label{sec:probes}
Most WCFMs encode a channel into $N$ tokens $\mathbf{z}_1,\dots,\mathbf{z}_N\in\mathbb{R}^d$. Since a receiver observes the channel through noise, we encode each channel at several signal-to-noise ratios (SNRs) by adding white Gaussian noise. A probe takes one vector per channel, so we 
reduce the tokens of the encoder to one vector $\mathbf{u}$. We call this reduction a readout and use three of them:
\begin{equation}
\begin{aligned}
\mathbf{u}_{\mathrm{M}}&=\frac{1}{N}\sum_{n=1}^{N}\mathbf{z}_n,\\
\mathbf{u}_{\mathrm{S}}&=\big[\bar{\mathbf{z}}_1;\dots;\bar{\mathbf{z}}_A\big],\quad
\mathbf{u}_{\mathrm{T}}=\big[\bar{\mathbf{z}}^{(1)};\dots;\bar{\mathbf{z}}^{(T)}\big],
\end{aligned}
\label{eq:readouts}
\end{equation}
where $[\,\cdot\,;\,\cdot\,]$ stacks vectors into a column vector, $\bar{\mathbf{z}}_a$ is the mean of the tokens of spatial position $a\in\{1,\dots,A\}$ over time and frequency, and $\bar{\mathbf{z}}^{(t)}$ is the mean of the tokens of time step $t\in\{1,\dots,T\}$ over space and frequency. The mean readout $\mathbf{u}_{\mathrm{M}}$ applies to every model. The spatial readout $\mathbf{u}_{\mathrm{S}}$ needs tokens that maintain a spatial axis, and the temporal readout $\mathbf{u}_{\mathrm{T}}$ needs tokens that maintain a time axis. They preserve how features change in space and over time, which the mean can cancel. Some WCFMs, such as CSI-CLIP~\cite{JiaYuLi2025}, give only one vector per channel, which then serves 
as $\mathbf{u}$.

A probe $g$~\cite{AlaBen2016} maps $\mathbf{u}$ to an estimate $\hat{\mathbf{y}}$ of a target $\mathbf{y}\in\mathbb{R}^J$, where $J=2$ for an angle and $J=1$ otherwise. The linear probe is $\hat{\mathbf{y}}=\mathbf{W}\mathbf{u}+\mathbf{b}$. We standardize each feature with its mean and standard deviation over the training links and fit the probe by ridge regression,
\begin{equation}
\mathbf{W}^{\star}=\arg\min_{\mathbf{W}}\sum_{i}\big\|\mathbf{y}_i-\boldsymbol{\mu}_{\mathbf{y}}-\mathbf{W}\mathbf{u}_i\big\|^2+\lambda\|\mathbf{W}\|_F^2,
\label{eq:ridge}
\end{equation}
where $\boldsymbol{\mu}_{\mathbf{y}}$ is the mean target of the training links. The intercept is not penalized. Since the standardized features have zero mean over the training links, %
its optimal value is $\mathbf{b}=\boldsymbol{\mu}_{\mathbf{y}}$. We use multilayer perceptrons (MLPs) with $L$ hidden layers as nonlinear probes,
\begin{equation}
g(\mathbf{u})=\mathbf{W}_{L+1}\,\sigma\big(\mathbf{W}_L\cdots\sigma(\mathbf{W}_1\mathbf{u}+\mathbf{b}_1)\cdots+\mathbf{b}_L\big)+\mathbf{b}_{L+1},
\label{eq:mlp}
\end{equation}
where $\sigma$ is the rectified linear unit. We fit each MLP on the standardized features of the training links by minimizing the mean squared error with 
AdamW~\cite{LosHut2019}.
The capacity of the probe increases with the number and width of its hidden layers. Probes of growing capacity separate what a representation holds from how easily it can be read~\cite{PimSapWil2020}.

On the $M$ test links, we score a probe by the coefficient of determination,
\begin{equation}
R^2=1-\frac{\sum_{i=1}^{M}\|\mathbf{y}_i-\hat{\mathbf{y}}_i\|^2}{\sum_{i=1}^{M}\|\mathbf{y}_i-\bar{\mathbf{y}}\|^2},
\label{eq:r2}
\end{equation}
where $\bar{\mathbf{y}}$ is the mean target over the test links. Thus, $R^2$ is the share of the variance of a quantity that the probe explains. A probe with $R^2=1$ predicts the quantity exactly, and a probe with $R^2=0$ does not perform better than predicting the mean. Since $R^2$ has no unit, we can compare it across quantities with different units, such as a delay and an angle, and average it within a group. However, it depends on the spread of a quantity over the test links, so we compare models only on the same test links. Usable information~\cite{XuZhaSon2020} is the information about a target that a 
family of predictors can extract. For linear predictors, it is equal to the best achievable $R^2$ times the total variance of the target. Thus, the $R^2$ of the linear probe measures normalized usable information.  
Processing cannot increase Shannon information, but it can increase usable information. Therefore, the probes can read a quantity from a representation even when they cannot read it from the raw channel. As a control, we fit every probe again on shuffled training targets. For MLPs, we also shuffle the validation targets. A control that scores near zero shows that the probe cannot fit arbitrary targets, so its score comes from the representation~\cite{HewLia2019}.
 
We set a negative $R^2$ to zero. Let $r_{\mathrm{lin}}$ be the $R^2$ of the linear probe and $r_{\mathrm{best}}$ the $R^2$ of the best probe, which is either the linear probe or one of the MLPs. We choose the hyperparameters and readout of each probe, and the best probe, on the validation links (Section~\ref{sec:data}). The linear probe can be the best one, since ridge regression has a closed-form optimum, while an MLP fits more noise on finite data. A choice made on validation links can score lower on test links, so we replace $r_{\mathrm{best}}$ with $\max(r_{\mathrm{best}},r_{\mathrm{lin}})$. Then, each quantity has three shares. The readily available share is $r_{\mathrm{lin}}$, the present but entangled share is $r_{\mathrm{best}}-r_{\mathrm{lin}}$, and the unread share is $1-r_{\mathrm{best}}$. For each group of Table~\ref{tab:targets}, we also report the means of $r_{\mathrm{lin}}$ and $r_{\mathrm{best}}$ over the quantities of the group.

Unread information may be absent from the input, or the encoder may have discarded it. To test whether the input holds it, let $r_{\mathrm{best}}^{\mathrm{raw}}$ be $r_{\mathrm{best}}$ computed with the raw channel in place of the representation, and let $\Delta=r_{\mathrm{best}}^{\mathrm{raw}}-r_{\mathrm{best}}$. We define the lost share as $\max(0,\Delta)$, the part of a quantity that the probes read from the raw channel but not from the representation. We estimate $\Delta$ on a finite set of test links, so part of it may come from the choice of these links. To show how large this part is, we compute a 95\% bootstrap interval for $\Delta$. It recomputes $\Delta$ on many test sets that are resampled from the original one, without refitting the probes. We resample spatial tiles of links instead of single links, because nearby links have similar channels and are not independent.

\section{Experimental Setup}
\label{sec:setup}

\subsection{Channel Data}
\label{sec:data}
We generate channels with CSIGen in four cities, two suburban towns, and two rural towns, as Table~\ref{tab:setup} lists. The angles of departure are taken at the base station (BS) and those of arrival at the user. One BS per city or town is held out as a test cell, i.e., no channel related to the held-out BS is used in pretraining. 
For validation, about 10\% of the remaining users are set aside in 
$50\times50$~m tiles, and the users within 10~m of a validation user are dropped. The channels of the remaining users form the pretraining pool of each type of scene (urban, suburban, or rural). The models of Section~\ref{sec:models_results} are pretrained on the urban pool. Some of the models of Section~\ref{sec:data_results} also use suburban and rural 
pools, as detailed in the next paragraph. The probes use the links between each user and its serving BS. The probes are trained and tested within each type of scene. A single isotropic antenna at the user cannot resolve angles, so we report the other 20 quantities of Table~\ref{tab:targets}. The validation channels track the pretraining loss, and their links to their serving BS tune the probes. 
The validation links are split into two halves, with each $50\times50$~m tile in only one half. The first half sets the ridge penalty and, for each MLP, the weight decay and the stopping epoch. The second half chooses the readout and the best probe on links that did not tune the probes. 

For the data study in Section~\ref{sec:data_results}, 13 pretraining datasets are built. The reference set contains 100k random channels of the urban pool with user speeds drawn from 8--30~m/s. Each of the other 12 datasets changes one property of the reference: (i) the user speed, set to zero or drawn from 0.5--2~m/s or 30--60~m/s, (ii) the multipath, with only the strongest path or up to the three strongest paths of each channel, (iii) the scene type, with all 95k channels of the suburban pool, all 88k channels of the rural pool, or 33k channels of each scene type, and (iv) the amount of data, with nested sets of 25k, 50k, 250k and all 554k urban channels. The datasets for (i) and (ii) keep the reference users and rebuild their channel responses from the stored ray-traced paths.

\begin{table}[t]
\caption{Data and evaluation setup.}
\vspace{-0.1in}
\label{tab:setup}
\centering
\footnotesize
\begin{tabularx}{\columnwidth}{@{}lX@{}}
\toprule
Scenes & \emph{Urban:} Boston, Chicago, New York, San Francisco. \emph{Suburban:} Irvine, Palo Alto. \emph{Rural:} Agua Dulce, Littlerock.
Ray-traced areas of 0.6--0.9~km per side. \\
Ray tracing & Sionna RT 2.2.0, up to 5 interactions (specular reflection, refraction and edge diffraction) per path \\
Band & 3.5~GHz, 32 subcarriers at 30~kHz \\
Time & 14 OFDM symbols, 33.3~$\mu$s apart \\
Base stations & 6 per city, 10~m above the roof. 4 per suburban and 3 per rural town, on 25~m and 35~m masts. 6 sectors each \\
Sector array & $4\times8$ UPA, $\lambda/2$ spacing, TR~38.901 element pattern~\cite{3GPP38901}, $10^\circ$ downtilt \\
User & one isotropic antenna, random speed in 8--30~m/s and random horizontal heading \\
Users & 200 per sector, 400 in the rural towns, path gain $\geq-150$~dB \\
Pretraining & training and validation channels. Urban 553,998, 65,965. Suburban 95,406, 11,652. Rural 88,458, 10,314 \\
Probes & train, val. and test links. Urban 108,812, 12,953, 24,709. Suburban 32,747, 3,956, 12,910. Rural 44,276, 5,166, 26,145 \\
Test tiles & tiles of $50\times50$~m. Urban 606. Suburban 236. Rural 314 \\
LoS share & Urban 47\%. Suburban 80\%. Rural 97\% \\
Bootstrap & 1,000 draws of test tiles \\
SNR & clean, 20, 10, 0~dB \\
\bottomrule
\end{tabularx}
\vspace{-0.2in}
\end{table}

\subsection{Models}
\label{sec:models}

Table~\ref{tab:models} lists the models on which we demonstrate ChaSE. We pretrain LWM, LWM-Temporal, WiMamba, WiMAE and ContraWiMAE with the recipes of their papers, and with the released code where the paper is unclear. Our channels cover a wider range of input power than the data of these recipes, and with the released input scalings, the pretraining of LWM, WiMAE, ContraWiMAE, and WiMamba fails on them. Therefore, each channel 
is scaled to a unit power for these models. LWM-Temporal does so by its own recipe. The mask ratio of WiMAE 
is raised from 0.3 to 0.9 over its first 100 epochs, because starting at 0.9 fails to learn 
on our dataset. Following the paper, ContraWiMAE is initialized from our pretrained WiMAE with %
a mask ratio of 0.9. LWM, WiMamba, WiMAE, and ContraWiMAE are built for a single OFDM symbol. However, our channels have 14 OFDM symbols. Therefore, the same antenna-subcarrier patch is stacked from all 14 symbols into one token, so that their number of tokens stays as published and only their input and output layers grow.

PilotWiMAE is pretrained in a single stage, with its scale loss and noise curriculum from the start, instead of the two stages of its paper. Four variants of PilotWiMAE are evaluated: (i) PilotWiMAE-NS, which drops its scale loss, (ii) PilotWiMAE-J, which replaces its factorized attention with joint space-time attention, (iii) PilotWiMAE-J-NS, which makes both changes, and (iv) PilotWiMAE-C, which adds the contrastive loss of ContraWiMAE. Sup-LoS trains the PilotWiMAE encoder from scratch with a linear head on the LoS condition. It shows what a representation keeps when it is trained for a single task.

Each model is pretrained for the number of 
optimization steps in its recipe. Three runs of Section~\ref{sec:data_results}, on static users, pedestrian speeds and the strongest path, become unstable during pretraining, so they are evaluated at their checkpoint with the lowest validation loss. The models also differ in the noise they see in pretraining. LWM-Temporal keeps only the first quarter of its delay bins, which removes most of the white noise, so its input is cleaner than the stated SNR. 

The raw channel enters the probes in two forms. Raw CSI takes the real and imaginary parts of every entry of the first OFDM symbol. 
Raw power takes the base-10 logarithm of the power of each entry. Motion shows only across symbols, so both baselines also have a version over all 14 symbols. 
The 14-symbol versions keep every fourth subcarrier, so that the ridge probe remains tractable. During validation, for each quantity, the raw baseline with the highest $r_{\mathrm{best}}$ and the one with the highest $r_{\mathrm{lin}}$ are chosen. This per-quantity choice is called the raw channel.

The MLP probes in~\eqref{eq:mlp} have $L=1$ hidden layer of 64 or 256 units, or $L=2$ hidden layers of 256 units. These sizes are fixed and not chosen on validation. Each MLP is trained from three random initializations, and the three $R^2$ values are averaged. The weight decay is either $10^{-4}$ or $10^{-2}$, with a learning rate of $10^{-3}$ and mini-batches of 2,048 links. The ridge penalty $\lambda$ in~\eqref{eq:ridge} is selected from 17 values, logarithmically spaced from $10^{-2}$ to $10^{6}$.

\begin{table}[t]
\caption{Models, their pretraining and their readouts.}
\vspace{-0.1in}
\label{tab:models}
\centering
\footnotesize
\begin{tabularx}{\columnwidth}{@{}Xlll@{}}
\toprule
Model & Readouts & Pretraining SNR & Steps (batch size) \\
\midrule
PilotWiMAE~\cite{GulGerJaf2026b, GulGerJaf2026c} & M, S, T & 40$\to$0~dB curriculum & 325k (512) \\
PilotWiMAE-NS, -J, -J-NS, -C & M, S, T & 40$\to$0~dB curriculum & 325k (512) \\
Sup-LoS & M, S, T & 0--40~dB & 108k (512) \\
LWM~\cite{AliChaAlk2025} & M, S & clean & 1.30M (128) \\
LWM-Temporal~\cite{AliMalHam2026} & M, S, T & 20--30~dB & 55k (32) \\
WiMamba~\cite{RavShl2026} & M, S & clean & 1.73M (32) \\
WiMAE~\cite{GulGerJaf2026a} & M, S & clean & 41k (4,096) \\
ContraWiMAE~\cite{GulGerJaf2026a} & M, S & 5--40~dB, one view & 41k + 20k (4,096) \\
\bottomrule
\end{tabularx}
\par\vspace{2pt}
\begin{minipage}{\columnwidth}\footnotesize
M, S, T: mean, spatial and temporal readouts of~\eqref{eq:readouts}.
\end{minipage}
\vspace{-0.3in}
\end{table}

\section{ChaSE in Practice}
\label{sec:results}
\subsection{Published WCFMs on the Same Data}
\label{sec:models_results}

\begin{figure*}[t]
\centering
\includegraphics[width=\textwidth]{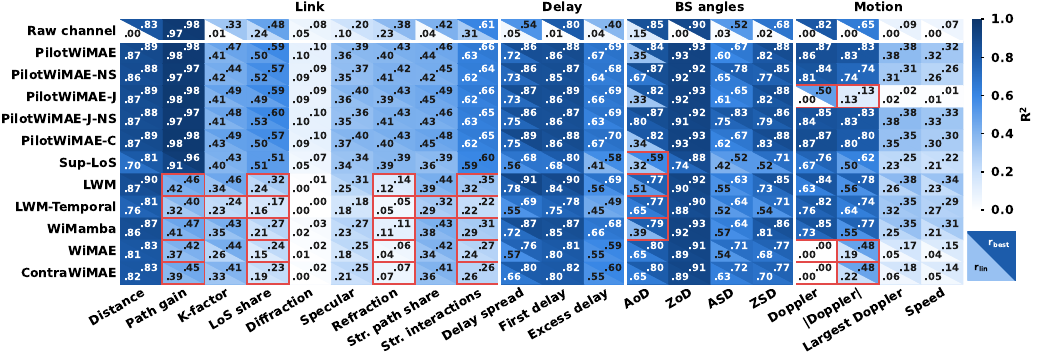}
\caption{The $R^2$ 
on the urban test cells. In each entry, the lower-left triangle shows $r_{\mathrm{lin}}$ and the upper-right triangle shows $r_{\mathrm{best}}$. A red border marks a lost share (Section~\ref{sec:probes}) whose 95\% bootstrap interval lies above 0.05. The angles at the user are omitted, since a single isotropic antenna cannot resolve them.}
\label{fig:chase}
\vspace{-0.1in}
\end{figure*}

\begin{figure*}[t]
\centering
\includegraphics[width=\textwidth]{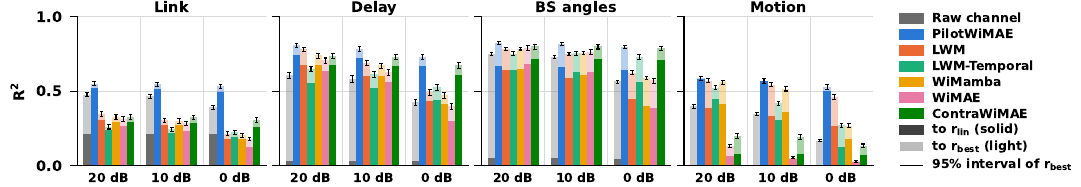}
\caption{The means of $R^2$ over the groups of Table~\ref{tab:targets} for the raw channel and the six published WCFMs on the urban test cells at 20, 10 and 0~dB. Fig.~\ref{fig:scenes} gives the clean values. The solid part of each bar is $r_{\mathrm{lin}}$, and the full bar is $r_{\mathrm{best}}$. The error bars are 95\% bootstrap intervals of $r_{\mathrm{best}}$.}
\label{fig:snr}
\vspace{-0.1in}
\end{figure*}

Unless stated otherwise, the probes are trained and tested on clean channels. In urban test cells, Fig.~\ref{fig:chase} shows whether each representation holds a quantity ($r_{\mathrm{best}}$), whether it is readily available ($r_{\mathrm{lin}}$), and whether the encoder has a lost share, marked by a red border. The shuffled-target controls of Section~\ref{sec:probes} reach an $R^2$ of at most 0.04 for every model of Fig.~\ref{fig:chase}. Therefore, the probes do not fit arbitrary 
targets. The best probe reads many quantities from the raw channel, such as the ZoD with an $r_{\mathrm{best}}$ of 0.90. However, the linear probe reads almost none of them from the raw channel, with an $r_{\mathrm{lin}}$ of at most 0.31 except for the path gain. 
 
\begin{figure*}[t]
\centering
\includegraphics[width=\textwidth]{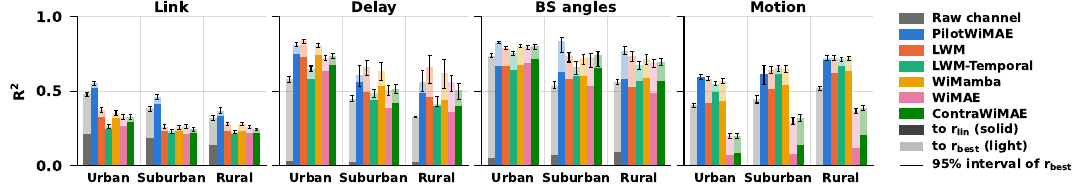}
\caption{The group means of $R^2$ of the raw channel and the six published WCFMs on clean channels of the urban, suburban and rural test cells. The solid part of each bar is $r_{\mathrm{lin}}$, and the full bar is $r_{\mathrm{best}}$. The error bars are 95\% bootstrap intervals of $r_{\mathrm{best}}$. 
}
\label{fig:scenes}
\vspace{-0.2in}
\end{figure*}

LWM, LWM-Temporal, WiMamba, WiMAE, and ContraWiMAE lose most of the usable path gain information, since each channel is normalized to unit power before their encoders (Section~\ref{sec:models}). They also lose the LoS share, the refraction share, and the number of interactions of the strongest path. Their loss of part of the link group persists at every SNR (Fig.~\ref{fig:snr}) and in every scene type (Fig.~\ref{fig:scenes}). WiMAE and ContraWiMAE also lose the signed Doppler shift and part of its magnitude, which the raw channel gives with 0.82 and 0.65, respectively. In contrast, LWM and WiMamba keep both, although they also lack a temporal readout and take the 14 symbols stacked in each token. Sup-LoS, trained only on the LoS condition, loses the AoD. PilotWiMAE-J loses the Doppler shift and its magnitude, while PilotWiMAE-J-NS keeps them, although the two differ only in the scale loss.

Some quantities are readily available in all self-supervised representations. For example, each of them reads the ZoD linearly almost as well as with its best probe, while the linear probe reads none of it from the raw channel. In contrast, several quantities are present but entangled, so only a nonlinear probe reads them well. The AoD is the clearest case. LWM and WiMamba show the same gap for the magnitude of the Doppler shift. Dropping the scale loss from PilotWiMAE and PilotWiMAE-J sharply raises the $r_{\mathrm{lin}}$ of the AoD, while its $r_{\mathrm{best}}$ barely changes. A nonlinear evaluation alone would hide that a linear head reads these quantities poorly. Finally, PilotWiMAE, LWM, LWM-Temporal, and WiMamba explain about a third of the variance of the largest Doppler magnitude and the user speed, while the $r_{\mathrm{best}}$ of the raw channel stays below 0.10. Unlike the Doppler shift of the strongest path, these two quantities depend on the Doppler shifts of all paths, which makes them harder to read.

Fig.~\ref{fig:snr} repeats the evaluation at 20, 10, and 0~dB, with the probes trained and tested at each SNR. In the delay group, the $r_{\mathrm{best}}$ of LWM and WiMamba falls sharply between 10 and 0~dB, close to that of the raw channel. For the angles at the base station, noise lowers the $r_{\mathrm{lin}}$ of LWM, WiMamba, and WiMAE more than their $r_{\mathrm{best}}$, so more of the information that they keep becomes entangled. In contrast, PilotWiMAE and ContraWiMAE change little in any group, as both see low SNRs in pretraining (Table~\ref{tab:models}). LWM-Temporal is also robust to noise in the delay and BS-angle groups. We attribute this to its input, which removes most of the white noise (Section~\ref{sec:models}).

In addition, Fig.~\ref{fig:scenes} evaluates these urban-pretrained models on suburban and rural test cells. In these cells, every encoder gives an $r_{\mathrm{lin}}$ higher than that of the raw channel in every group. Similarly, their $r_{\mathrm{best}}$ is higher in the delay, BS-angle, and motion groups, with two exceptions. In the suburban delay group, the interval of LWM-Temporal overlaps that of the raw 
channel. In the motion group, WiMAE and ContraWiMAE stay below the raw channel. Since $R^2$ depends on the spread of a quantity, which changes with the scene type, we compare only the gap between $r_{\mathrm{best}}$ and $r_{\mathrm{lin}}$ and the width of the intervals across scene types. For LWM, WiMamba, WiMAE, and ContraWiMAE, this gap grows in the delay group from urban to suburban to rural, so the delays become harder to read linearly. The 95\% intervals of their $r_{\mathrm{best}}$ also widen, while that of the raw channel remains narrow. This suggests that the encoders transfer unevenly to these unseen scene types, well in some areas and poorly in others.

\subsection{Controlled Changes of the Pretraining Data}
\label{sec:data_results}

PilotWiMAE, the only 
one of the six published WCFMs in Section~\ref{sec:models_results} without a lost share in any group, is pretrained on the 13 datasets of Section~\ref{sec:data} with the same recipe and 325k 
optimization steps. Table~\ref{tab:data} provides the group means of $r_{\mathrm{best}}$ on urban and rural test cells, and the mean of the four group means on suburban test cells. Its row ``Urban, 554k'' is the PilotWiMAE of Section~\ref{sec:models_results}.

\begin{table}[t]
\caption{$r_{\mathrm{best}}$ of PilotWiMAE pretrained on different data.}
\vspace{-0.1in}
\label{tab:data}
\centering
\small
\setlength{\tabcolsep}{3.2pt}
\begin{tabular*}{\columnwidth}{@{\extracolsep{\fill}}lccccccccc@{}}
\toprule
 & \multicolumn{4}{c}{Urban} & \multicolumn{4}{c}{Rural} & \\
\cmidrule(lr){2-5}\cmidrule(lr){6-9}
Pretraining & L & D & B & M & L & D & B & M & Sub. \\
\midrule
Urban, 100k & .55 & .82 & .82 & .59 & .38 & .57 & .78 & .72 & .65 \\
\midrule
Static users & .55 & .82 & .82 & .26 & .45 & .57 & .80 & .65 & .65 \\
Pedestrian & .55 & .82 & .82 & .25 & .44 & .58 & .78 & .65 & .64 \\
High speed & .55 & .81 & .82 & .63 & .44 & .59 & .78 & .73 & .67 \\
\midrule
Strongest path & .50 & .68 & .76 & .59 & .34 & .46 & .66 & .73 & .55 \\
Three paths & .55 & .81 & .82 & .60 & .37 & .59 & .79 & .73 & .64 \\
\midrule
Rural scenes & .51 & .67 & .76 & .58 & .45 & .61 & .80 & .73 & .66 \\
Suburban scenes & .51 & .70 & .77 & .58 & .40 & .63 & .78 & .73 & .67 \\
Mixed scenes & .55 & .80 & .82 & .63 & .41 & .74 & .79 & .73 & .66 \\
\midrule
Urban, 25k & .54 & .80 & .81 & .57 & .40 & .48 & .75 & .70 & .61 \\
Urban, 50k & .54 & .81 & .82 & .61 & .37 & .49 & .77 & .72 & .63 \\
Urban, 250k & .55 & .83 & .83 & .60 & .45 & .64 & .77 & .73 & .66 \\
Urban, 554k & .55 & .81 & .83 & .60 & .37 & .56 & .77 & .72 & .63 \\
\bottomrule
\end{tabular*}
\par\vspace{2pt}
\begin{minipage}{\columnwidth}\footnotesize
L, D, B, M: link, delay, BS-angle and motion groups. Sub.: mean of the four groups on the suburban test cells. The first row is the reference.
\end{minipage}
\vspace{-0.3in}
\end{table}

Changing only the user speed alters only the Doppler shifts of the paths, so we expect only the motion group to change, and Table~\ref{tab:data} confirms this. With static users or pedestrian speeds, the $r_{\mathrm{best}}$ of the motion group on the urban test cells falls from 0.59 to 0.26 and 0.25, while the other urban groups barely change. At 3.5~GHz and 2~m/s, the Doppler shift is at most about 23~Hz and barely shows over 14 OFDM symbols, so pedestrian channels look almost static, unlike those of the test users at 8--30~m/s. 
Pretraining with faster users, at 30--60~m/s, raises the motion group only slightly. Similarly, keeping only the strongest path removes the delay and angular spreads, and the delay and BS-angle groups fall. They fall only partly, since they also hold quantities of the strongest path itself, such as its angles, and the probes still see the full test channels. Three paths already recover the reference in every column. We attribute this to the power weighting of the spreads and shares (Table~\ref{tab:targets}), as the three strongest paths carry almost all of the power in our urban pretraining channels.

Moreover, urban pretraining transfers to the rural scenes much better than rural pretraining transfers to the cities. Rural pretraining lowers the urban delay and BS-angle groups as much as keeping only the strongest path, while on the rural test cells, the urban reference comes within 0.04 of rural pretraining in these groups. This is consistent with the rural channels, which are mostly LoS (Table~\ref{tab:setup}) and have far fewer paths and almost no delay or angular spread. The smaller rural set does not explain the drop, since even 25k urban channels keep these groups within 0.02 of the reference. Suburban pretraining also lowers the urban delay and BS-angle groups, while on suburban test cells, the urban reference comes close to suburban pretraining. The mix of the three scene types keeps the urban scores and gives the highest rural delay group. Finally, beyond 50k channels, more urban data barely changes the urban groups, and the suburban mean and the rural groups do not rise steadily with it.

\section{Conclusion}
\label{sec:conclusion}

We introduced ChaSE, an open-source framework that evaluates WCFMs through physical quantities with ground truth from ray-traced paths, and that separates readily available, entangled and lost information. It only needs a frozen representation and applies to any WCFM. ChaSE's per-quantity scores can guide choices of model design and pretraining data. Thus, ChaSE is a step toward the interpretability of WCFMs and toward a common, task-independent benchmark for what they learn, an unmet need in the field. ChaSE has two inherent limits. It needs the true parameters of every path, which ties it to simulated channels, and it detects only what its probes can read. Next, we plan to extend ChaSE to measured channels through the quantities that positioning data can label, such as the distance and the user speed. We also aim to apply ChaSE to more WCFMs, datasets and system models.

\bibliographystyle{IEEEtran}
\bibliography{references}

\begin{thebibliography}{10}
\providecommand{\url}[1]{#1}
\csname url@samestyle\endcsname
\providecommand{\newblock}{\relax}
\providecommand{\bibinfo}[2]{#2}
\providecommand{\BIBentrySTDinterwordspacing}{\spaceskip=0pt\relax}
\providecommand{\BIBentryALTinterwordstretchfactor}{4}
\providecommand{\BIBentryALTinterwordspacing}{\spaceskip=\fontdimen2\font plus
\BIBentryALTinterwordstretchfactor\fontdimen3\font minus \fontdimen4\font\relax}
\providecommand{\BIBforeignlanguage}[2]{{%
\expandafter\ifx\csname l@#1\endcsname\relax
\typeout{** WARNING: IEEEtran.bst: No hyphenation pattern has been}%
\typeout{** loaded for the language `#1'. Using the pattern for}%
\typeout{** the default language instead.}%
\else
\language=\csname l@#1\endcsname
\fi
#2}}
\providecommand{\BIBdecl}{\relax}
\BIBdecl

\bibitem{AliChaAlk2025}
S.~Alikhani \emph{et~al.}, ``{LWM}: A pre-trained wireless foundation model for universal feature extraction,'' in \emph{Proc. IEEE Int. Conf. Mach. Learn. Commun. Netw. ({ICMLCN})}, 2025.

\bibitem{LiuLiuGao2026}
B.~Liu \emph{et~al.}, ``{WiFo-2}: A generalist foundation model unifies heterogeneous wireless system design,'' \emph{Natl. Sci. Rev.}, vol.~13, 2026, art. no. nwag500.

\bibitem{GulGerJaf2026a}
B.~Guler \emph{et~al.}, ``A multi-task foundation model for wireless channel representation using contrastive and masked autoencoder learning,'' \emph{IEEE J. Sel. Areas Commun.}, vol.~44, pp. 4489--4504, 2026.

\bibitem{RavShl2026}
T.~Raviv and N.~Shlezinger, ``{WiMamba}: Linear-scale wireless foundation model,'' 2026, arXiv:2603.26367.

\bibitem{AboMohAbo2025}
A.~Aboulfotouh \emph{et~al.}, ``{6G} {WavesFM}: A foundation model for sensing, communication, and localization,'' \emph{IEEE Open J. Commun. Soc.}, vol.~6, pp. 6792--6807, 2025.

\bibitem{AliMalHam2026}
S.~Alikhani \emph{et~al.}, ``{LWM-Temporal}: Sparse spatio-temporal attention for wireless channel representation learning,'' in \emph{Proc. IEEE Int. Conf. Commun. ({ICC})}, 2026.

\bibitem{JiaRuaXu2026}
J.~Jiang \emph{et~al.}, ``{CSI-MAE}: A masked autoencoder-based channel foundation model,'' 2026, arXiv:2601.03789.

\bibitem{GulGerJaf2026b}
B.~Guler \emph{et~al.}, ``{PilotWiMAE}: Pilot-native representation learning for wireless channels,'' 2026, arXiv:2605.22856.

\bibitem{GulGerJaf2026c}
B.~Guler \emph{et~al.}, ``{PilotWiMAE}: Wireless channel pilots are all you need,'' Presented at the {AI4NextG} Workshop, {ICML}, 2026.

\bibitem{MohAboAbo2026}
A.~Mohamed \emph{et~al.}, ``{LatentWave}: {JEPA} pretraining for wireless foundation models,'' 2026, arXiv:2606.06373.

\bibitem{JiaYuLi2025}
J.~Jiang \emph{et~al.}, ``A {MIMO} wireless channel foundation model via {CIR}-{CSI} consistency,'' in \emph{Proc. IEEE Int. Conf. Mach. Learn. Commun. Netw. ({ICMLCN})}, 2025.

\bibitem{JiaXiaXu2025}
T.~Jiao \emph{et~al.}, ``Addressing the curse of scenario and task generalization in {AI}-{6G}: A multi-modal paradigm,'' \emph{IEEE Trans. Wireless Commun.}, vol.~24, pp. 7377--7391, 2025.

\bibitem{GudSzeJoe2026}
B.~Guda \emph{et~al.}, ``{MultiPathFormer}: Towards a foundation model for multipath wireless propagation,'' 2026, arXiv:2608.05076.

\bibitem{YazGha2026}
V.~Yazdnian and Y.~Ghasempour, ``A multi-modal foundational model for wireless communication and sensing,'' 2026, arXiv:2602.04016.

\bibitem{KhaAlAls2026}
N.~Khan \emph{et~al.}, ``A comprehensive survey of wireless foundation models for {AI}-native {6G} networks,'' 2026, arXiv:2608.14694.

\bibitem{PacRodAbo2026}
A.~M. Pacheco~Huachaca \emph{et~al.}, ``Wireless foundation models: State-of-the-art and open challenges,'' 2026, arXiv:2609.04707.

\bibitem{ZhaLyuRen2026}
C.~Zhang \emph{et~al.}, ``{HeterCSI}: Channel-adaptive heterogeneous {CSI} pretraining framework for generalized wireless foundation models,'' 2026, arXiv:2601.18200.

\bibitem{AitHoyNim2025}
F.~A{\"\i}t~Aoudia \emph{et~al.}, ``{Sionna RT}: Technical report,'' 2025, arXiv:2504.21719.

\bibitem{AlaBen2016}
G.~Alain and Y.~Bengio, ``Understanding intermediate layers using linear classifier probes,'' 2016, arXiv:1610.01644.

\bibitem{LosHut2019}
I.~Loshchilov and F.~Hutter, ``Decoupled weight decay regularization,'' in \emph{Proc. Int. Conf. Learn. Represent. ({ICLR})}, 2019.

\bibitem{PimSapWil2020}
T.~Pimentel \emph{et~al.}, ``{P}areto probing: Trading off accuracy for complexity,'' in \emph{Proc. Conf. Empirical Methods Nat. Lang. Process. ({EMNLP})}, 2020.

\bibitem{XuZhaSon2020}
Y.~Xu \emph{et~al.}, ``A theory of usable information under computational constraints,'' in \emph{Proc. Int. Conf. Learn. Represent. ({ICLR})}, 2020.

\bibitem{HewLia2019}
J.~Hewitt and P.~Liang, ``Designing and interpreting probes with control tasks,'' in \emph{Proc. Conf. Empirical Methods Natural Lang. Process. and Int. Joint Conf. Natural Lang. Process. ({EMNLP-IJCNLP})}, 2019.

\bibitem{3GPP38901}
{3GPP}, ``{Study on channel model for frequencies from 0.5 to 100 GHz},'' 3GPP, Technical Report 38.901, 2026, {V19.5.0}.

\end{thebibliography}

\end{document}